\documentclass[floatfix,twocolumn,aps,prb,superscriptaddress]{revtex4-2}
\usepackage[T1]{fontenc}
\usepackage{float}
\usepackage{multirow}
\usepackage{amsmath}
\usepackage{graphicx}
\usepackage{xcolor}
\usepackage{hyperref}

\begin{abstract}
Color centers in diamond are promising platforms for quantum technologies, with well-established examples including the nitrogen-vacancy and silicon-vacancy centers. However, the optical properties of many impurity-vacancy complexes remain largely unexplored. Here, we employ first-principles density functional theory calculations to investigate chlorine- and bromine-vacancy complexes in diamond. Our results reveal optically active electronic transitions in several configurations, although strong electron-phonon coupling generally limits their suitability as coherent optical emitters. Among the defects investigated, the negatively charged bromine-vacancy complex emerges as the most promising candidate, combining relatively low formation energy with optical properties comparable to established diamond color centers.
\end{abstract}

\begin{document}
\title{Chlorine- and bromine-vacancy color centers in diamond}
\author{P\'eter Udvarhelyi}
\email{udvarhelyi.peter@nims.go.jp}
\affiliation{International Center for Young Scientists, National Institute for Materials Science, 1-1 Namiki, Tsukuba, Ibaraki 305-0044, Japan}
\maketitle

\section{Introduction}

Point defects in wide-bandgap semiconductors have emerged as promising platforms for quantum technologies, with applications ranging from quantum communication and sensing to quantum information processing~\cite{Weber_2010, Hensen_2015, Pezzagna_2021, Pompili_2021, Katsumi_2025}. Their localized electronic states can host optically addressable spin qubits, offering long coherence times together with optical initialization and readout~\cite{Wolfowicz_2021}. Among these materials, diamond has attracted particular attention owing to its large bandgap, exceptional thermal conductivity, and availability of high-quality single crystals. The success of the nitrogen-vacancy (NV) center~\cite{Davies_1976, Doherty_2013, Gali_2018} has motivated extensive efforts to identify alternative diamond color centers with improved optical and spin properties~\cite{Lee_2013, Luhmann_2018, Harris_2020, Pershin_2021, Thiering_2021, Corte_2023}. In particular, group-IV impurity-vacancy complexes, including the silicon-vacancy (SiV), germanium-vacancy (GeV), tin-vacancy (SnV), and lead-vacancy (PbV) centers, have attracted considerable interest because of their inversion symmetry and favorable optical characteristics~\cite{Bradac_2019, Qiu_2023, Qiu_2026}. Nevertheless, identifying new color centers remains an important objective, as the requirements for optical brightness, spin coherence, spectral stability, and controlled fabrication are challenging to satisfy simultaneously.

Halogen impurities constitute a comparatively unexplored class of dopants in diamond. Their high electronegativity and variation in atomic size can strongly influence local bonding configurations and the electronic structure of the surrounding lattice. Experimental studies have demonstrated the incorporation of halogens into diamond through crystal growth and ion implantation, as well as the formation of associated defect centers~\cite{Hadenfeldt_1998, Schmidt_1998, Schmidt_1999, Luhmann_2018, Tchernij_2020, Kaminsky_2025}. Notably, the recent experimental observation of fluorine-related color centers~\cite{Tchernij_2020, Tchernij_2026} has highlighted the potential of halogen impurities for engineering optically active defects in diamond. 

Several first-principles studies have examined the structural, electronic, and thermodynamic properties of halogen impurities in diamond~\cite{Goss_2005, Yan_2009, Filippatos_2025, Yin_2025, Li_2026, Puthirath_2026}. Goss \textit{et al.} demonstrated that implanted impurities can interact strongly with vacancies, favoring the formation of impurity-vacancy complexes over isolated substitutional configurations~\cite{Goss_2005}. Such complexes can exhibit electronic structures substantially different from those of their isolated constituents, potentially giving rise to localized states suitable for optical applications. Subsequently, Yan \textit{et al.} found that substitutional incorporation is energetically preferred over interstitial incorporation, with formation energies increasing toward heavier halogen species~\cite{Yan_2009}. They further identified acceptor-like behavior for substitutional fluorine and donor-like behavior for the heavier halogens. Importantly, their calculations predicted strong vacancy binding for chlorine, bromine, and iodine impurities, resulting in stable complexes that introduce deep electronic states within the diamond bandgap. More recently, Filippatos \textit{et al.} proposed negatively charged substitutional fluorine as a potential optically addressable qubit and suggested ion implantation as a possible fabrication route despite its relatively high formation energy~\cite{Filippatos_2025}. Subsequent experimental observations of fluorine-related color centers have further motivated investigations of halogen-based quantum defects~\cite{Tchernij_2026}. Additional theoretical studies have also reported deep defect states and pronounced modifications of the electronic and optical properties of diamond induced by halogen impurities~\cite{Li_2026}. Beyond diamond, chlorine-vacancy centers in 4H-SiC have been predicted to exhibit NV-like spin and optical properties combined with telecom-wavelength emission~\cite{Lindvall_2023}. These findings suggest that vacancy complexes involving heavier halogens merit further study as potential quantum defects.

Despite these developments, research on halogen-related color centers in diamond has largely concentrated on fluorine. Its comparatively low formation energy makes fluorine thermodynamically more favorable than heavier halogens under the conditions considered in previous studies. However, thermodynamic stability alone does not determine the suitability of a defect for quantum applications. Many established diamond color centers are fabricated under non-equilibrium conditions through ion implantation followed by thermal annealing. Consequently, recent high-throughput computational searches have considered candidates with high formation energies, emphasizing their electronic, optical, and spin properties alongside potential fabrication routes~\cite{Davidsson_2024, Davidsson_2025}. Furthermore, absolute formation energies depend on the chosen chemical potentials, complicating direct comparisons between chemically distinct impurity species. The relative stability of competing configurations containing the same impurity species therefore provides a more direct measure of their thermodynamic preference. This consideration motivates a closer examination of chlorine- and bromine-related defects, whose potential as optically active centers remains insufficiently understood.

In particular, the structural, thermodynamic, magnetic, and optical properties of chlorine- and bromine-vacancy complexes have not yet been systematically characterized. Their larger atomic sizes and distinct bonding characteristics, compared with fluorine, may favor different vacancy-associated geometries and electronic configurations. Such differences could give rise to defect states and optical transitions that are not readily anticipated from the behavior of fluorine-related centers. Establishing the relationship between defect geometry, charge-state stability, and optical activity is therefore essential for assessing the potential of these heavier halogen impurities.

In this work, we employ first-principles density functional theory calculations to systematically investigate chlorine- and bromine-related defects in diamond. We examine interstitial and substitutional chlorine impurities together with their vacancy complexes, evaluating their formation energies, charge-transition levels, and relaxed atomic structures. We further characterize their electronic and magnetic properties with particular emphasis on the localized defect states. To assess their potential as emitters, we investigate their excited-state electronic structure, zero-phonon-line (ZPL) energies, phonon sidebands, and optical transition dipole moments. Our results establish the relative stability and optical characteristics of chlorine- and bromine-related defects and identify the negatively charged bromine-vacancy complex as a promising candidate for further investigation.

\section{Methods}
Density functional theory calculations were employed within the plane‑wave formalism as implemented in the VASP package~\cite{VASP1, VASP2, VASP3, VASP4}. The kinetic‑energy cutoff was set to 420 eV for the plane‑wave basis. Core electrons were treated using the projector‑augmented‑wave (PAW) method~\cite{PAW1, PAW2}. A periodic $4\times4\times4$ diamond supercell was employed as the model for the host material, which allows a single k-point Brillouin-zone sampling at the $\Gamma$-point. The Perdew-Burke-Ernzerhof (PBE) functional was used for the phonon calculations~\cite{PBE}. All other results were obtained using the Heyd-Scuseria-Ernzerhof (HSE06) hybrid functional~\cite{HSE}. Structural optimization was performed in all the calculations until the atomic forces were reduced below 0.01 eV/{\AA}. 

The formation energy in the $q$ charge state of the defect, formed by $n$ different $i$ species, was calculated as
\begin{equation}
E_{\text{f}}^{q}=E_{\text{defect}}^{q}-E_{\text{host}}-\sum_{i}\mu_i n_i +qE_{\text{Fermi}}\text{,}
\end{equation}
where $\mu_i$ are the chemical potentials derived from bulk diamond and diatomic halogen gas molecule calculations.
Total energies in charged systems were corrected using the method of Freysoldt {\it et al.}~\cite{Freysoldt_2009, Freysoldt_2018}.
The binding energies of complex defects were calculated as
\begin{equation}
E_{\text{b}}=E_{\text{product}}-\sum_i^{j} E_{\text{constituent}, i}+(j-1)E_{\text{host}}\text{,}
\end{equation}
where the energies of products and constituents are taken from supercell calculations. Thus, the last correction term eliminates double counting of the lattice atoms.

Excited states were calculated using the $\Delta$SCF method of constrained orbital occupations~\cite{Xiong_2025}.
Transition dipole moments ($\mu$) were calculated using the ground-state pseudo-wavefunctions of the Kohn-Sham levels involved in the transition, as implemented in the VaspBandUnfolding code~\cite{Zheng}. Optical lifetimes ($\tau$) were calculated using the Wigner-Weisskopf formula~\cite{Weisskopf_1997} as
\begin{equation}
    \frac{1}{\tau}=\frac{2(2\pi)^{3}n_r E_{\text{ZPL}}^{3}\left|\mathbf{\mu}\right|^2}{3\varepsilon_0 h^4 c^3},
\end{equation}

We calculate the zero-field splitting (ZFS) originating from the electron spin (S) dipolar interaction for $S>1/2$ systems described by the Hamiltonian
\begin{equation}
    \hat{H}_{\text{SS}}=D\left(\hat{S}_{z}^2-\frac{S\left(S+1\right)}{3}\right)+E\left(\hat{S}_{x}^2-\hat{S}_{y}^2\right)\text{,}
\end{equation}
where $D$ and $E$ are the axial and rhombic ZFS parameters, respectively. The ZFS parameters were evaluated in the VASP package at the PBE level using the HSE-relaxed geometries.
Atomic structures and isosurfaces are visualized in the VESTA code~\cite{Momma_2011}.

\section{Results}
\begin{figure}
\centering
\includegraphics[width=0.85\linewidth]{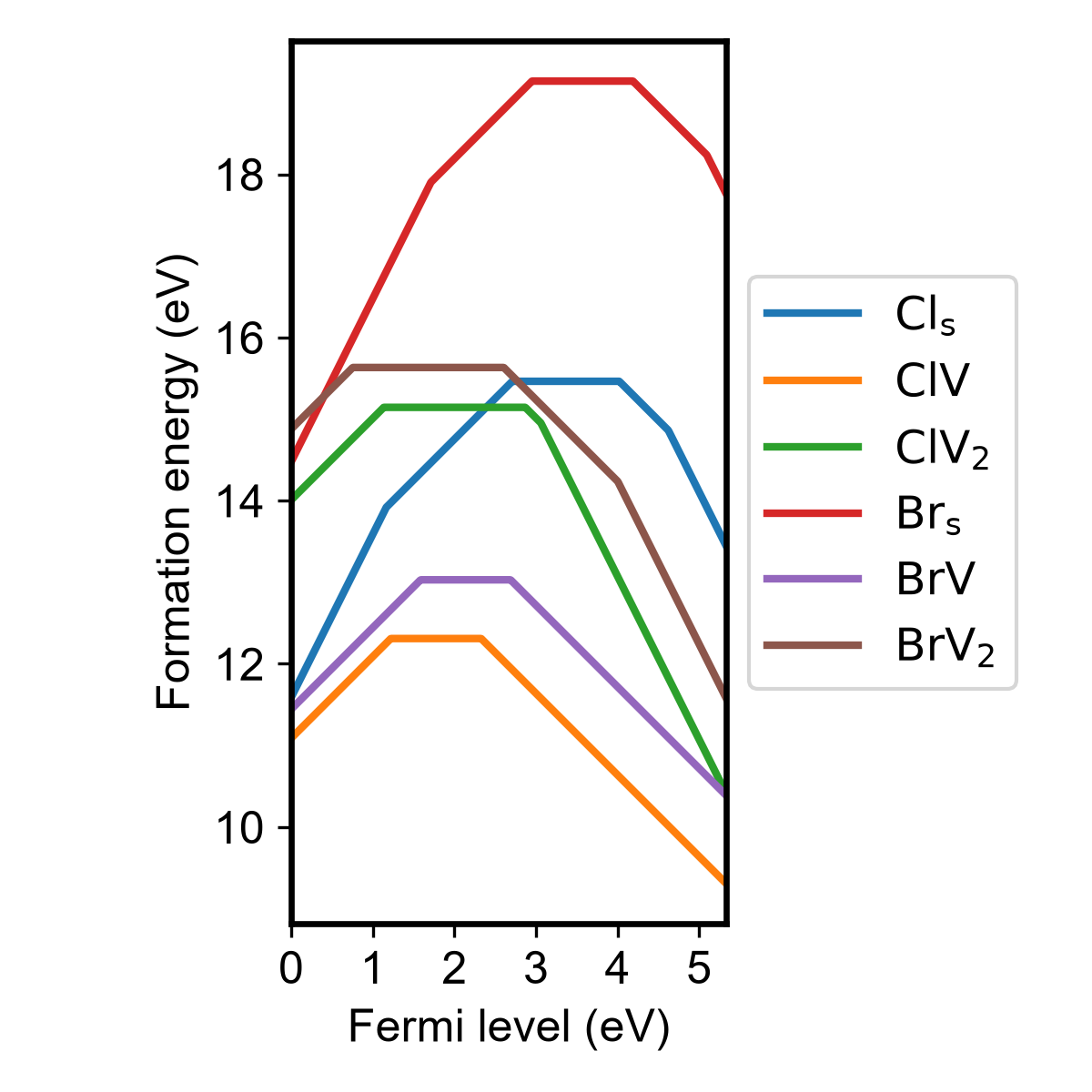}
\caption{Formation energy diagram of the calculated defects. Fermi energy values are shown within the calculated diamond band gap.}
\label{fig:formation}
\end{figure}

We begin by examining the formation thermodynamics of the investigated defects, summarized in the formation-energy diagram in Fig.~\ref{fig:formation}. The charge-transition levels of corresponding Cl- and Br-containing defects occur at similar positions within the band gap, suggesting qualitatively similar electronic structures, as discussed below. We therefore consider these related complexes together. 

Isolated substitutional Cl and Br impurities act as deep donors, with their $(+/0)$ transition levels located near the middle of the bandgap. Consequently, their neutral and positive charge states are favored depending on the Fermi-level position. Substitutional Cl is energetically favored over its Br counterpart by more than 3 eV. Both impurities exhibit a strong tendency to bind with vacancies, forming ClV and BrV complexes. This stabilization is reflected in their large binding energies, as the dissociation reaction $\text{XV}^0\rightarrow \text{X}^0+\text{V}^0$ is endothermic by 10.2 eV and 13.2 eV for $\text{X}=\text{Cl}_\text{s}$ and $\text{X}=\text{Br}_\text{s}$, respectively. The stronger vacancy binding of Br compensates for the higher formation energy of substitutional Br, resulting in formation energies comparable to those of ClV. Consequently, ClV and BrV exhibit the lowest formation energies among the investigated defects, with binding energies exceeding the approximately 7 eV formation energy of an isolated neutral vacancy.

Unlike their substitutional counterparts, ClV and BrV exhibit deep acceptor behavior, with $(0/-)$ charge-transition levels approaching the middle of the band gap. Their neutral charge states are stable over a Fermi-level interval of approximately 1 eV, whereas the negative charge states dominate throughout most of the upper half of the band gap. This broad thermodynamic stability range suggests that both charge states may be experimentally accessible, with the negative charge states favored under sufficiently high Fermi-level conditions.

We further investigate the incorporation of a second vacancy, leading to the formation of $\text{XV}_{2}$ complexes. The $\text{ClV}_{2}$ defect exhibits a narrow stability range for its singly negative charge state, with an effective $(0/-2)$ transition level near midgap. Consequently, the neutral and doubly negative charge states are thermodynamically favored over broad Fermi-level ranges. In contrast, $\text{BrV}_{2}$ exhibits conventional single-acceptor behavior, qualitatively resembling that of BrV. Both $\text{XV}_{2}$ complexes remain strongly bound with binding energies of 4.2 eV and 4.4 eV for $\text{ClV}_{2}$ and $\text{BrV}_{2}$, respectively. However, these values are lower than the formation energy of an isolated vacancy, resulting in higher formation energies for $\text{XV}_{2}$ than for the corresponding XV defects. If this trend of decreasing vacancy binding energies persists for larger vacancy aggregates, ClV and BrV are expected to be thermodynamically favored in diamond regions with relatively low vacancy concentrations following implantation. The pronounced stabilization of halogen-vacancy complexes is consistent with the earlier findings of Yan \textit{et al.}~\cite{Yan_2009}.

\begin{table*}[t]
  \centering
  \caption{Ground-state properties of the selected defects in their thermodynamically favorable charge states, together with additional charge states that exhibit high-spin configurations. Superscript labels indicate the charge state. The nn distances correspond to the unique halogen-carbon nearest-neighbor bond lengths. Parameters for the dipolar electron-spin interaction part of the ZFS are listed for high-spin states.}
  \label{tab:ground}
  \begin{tabular}{cccccc}
defect & spin & point group & nn distances (\AA) & ZFS $D$ (GHz) & ZFS $E$ (GHz)\\\hline
$\text{Cl}_\text{s}^+$ & 1  & $\text{C}_{2\text{v}}$ & 1.68, 2.02 & 3.24 & 0.84\\
$\text{Cl}_\text{s}^0$ & 3/2  & $\text{C}_{2\text{v}}$ & 1.72, 2.04 & 1.23 & 0.24\\
$\text{Cl}_\text{s}^-$ & 1  & $\text{C}_{2\text{v}}$ & 1.72, 2.07 & 3.53 & 0.52\\
$\text{ClV}^0$ & 1/2 & $\text{D}_{3\text{d}}$ & 2.00\\
$\text{ClV}^-$ & 0 & $\text{D}_{3\text{d}}$ & 2.01\\
$\text{ClV}_{2}^0$ & 1/2 & $\text{C}_{1\text{h}}$ &  1.94, 1.97, 2.08\\
$\text{ClV}_{2}^{-2}$ & 3/2 & $\text{C}_{1\text{h}}$ & 1.93, 2.09, 2.26 & -0.32 & 0.04 \\\hline
$\text{Br}_\text{s}^+$ & 1  & $\text{C}_{3\text{v}}$ & 1.85, 2.10 & -1.96 & 0\\
$\text{Br}_\text{s}^0$ & 3/2  & $\text{C}_{2\text{v}}$ & 1.87, 2.13 & 0.87 & 0.20\\
$\text{Br}_\text{s}^-$ & 1  & $\text{C}_{2\text{v}}$ & 1.84, 2.07 & 2.78 & 0.30\\
$\text{BrV}^0$ & 1/2 & $\text{D}_{3\text{d}}$ & 2.04\\
$\text{BrV}^-$ & 0 & $\text{D}_{3\text{d}}$ & 2.05\\
$\text{BrV}_{2}^0$ & 1/2 & $\text{C}_{1\text{h}}$ & 2.00, 2.05, 2.08 \\
$\text{BrV}_{2}^{-}$ & 1 & $\text{C}_{1\text{h}}$ &  2.02, 2.05, 2.08 & 2.69 & 0.17
  \end{tabular}
\end{table*}

\begin{figure*}
\centering
\includegraphics[width=\linewidth]{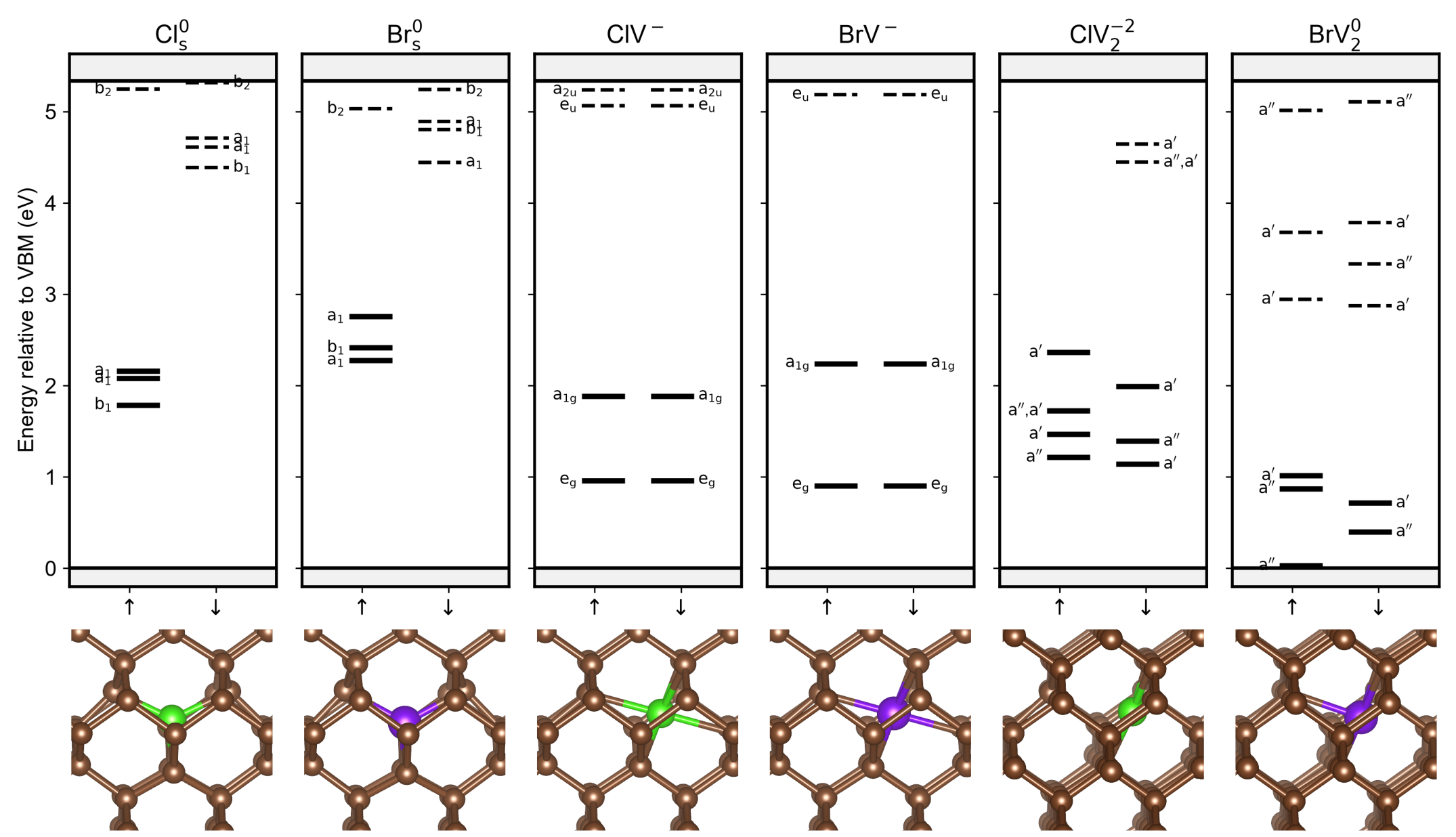}
\caption{Kohn-Sham defect levels of the neutral substitutional impurities and selected defect states exhibiting promising calculated optical properties. Levels are labelled according to the irreducible representations in the point group of the defect. Each structure is visualized under its corresponding diagram.}
\label{fig:levels}
\end{figure*}

\begin{table}[t]
  \centering
  \caption{Optical properties of the lowest-energy dipole-allowed transitions in selected defect structures. Only the calculations resulting in a stable excited state combined with a relatively short optical lifetime ($\tau$) are shown. $S_\text{HR}$ is the Huang-Rhys factor.}
  \label{tab:optical}
  \begin{tabular}{cccc}
defect &ZPL (eV) & $\tau$ (ns) &  $S_{\text{HR}}$ \\\hline
$\text{ClV}^0$  & 1.69 & 70 &  10.8\\
$\text{ClV}^-$ & 2.34 & 8 &  6.1 \\
$\text{ClV}_{2}^{-2}$ & 1.60 & 147 & 7.8 \\\hline
$\text{BrV}^0$  & 2.23 & 10 & 8.0 \\
$\text{BrV}^-$  & 2.48 & 7 & 2.6 \\
$\text{BrV}_{2}^{0}$  & 0.72 & 1779 & 2.8
  \end{tabular}
\end{table}

We next examine the ground-state geometries and electronic structures of the investigated defects. Table~\ref{tab:ground} summarizes the total spin, point group symmetry, and nearest-neighbor halogen-carbon distances for selected charge states exhibiting high thermodynamic stability or high spin configurations. The calculated properties of the substitutional defects are in good agreement with those reported by Filippatos {\it et al.}, including the prediction of high-spin ground states~\cite{Filippatos_2025}. Fig.~\ref {fig:levels} illustrates the calculated electronic structure and atomic geometries of the neutral substitutional defects. Notable differences from previous results are found in the spin states of the $\text{Br}_\text{s}^+$ defect and the geometry of the $\text{Br}_\text{s}^0$ defect, which we attribute to the different exchange-correlation functionals employed. Our calculations further reveal that the ClV and BrV complexes adopt high-symmetry split-vacancy configurations in the diamond lattice. In their negatively charged states, the highest-energy occupied defect level corresponds to a non-degenerate, totally symmetric bonding orbital, as illustrated in Fig.~\ref{fig:levels}, consistent with their low-spin ground states. The distinct charge-state stability of the $\text{XV}_{2}$ complexes is reflected in their level structure shown in Fig.~\ref{fig:levels}. Despite these differences, both $\text{XV}_{2}$ complexes exhibit low-symmetry geometry and high-spin ground states in their thermodynamically stable negatively charged states. Several of the investigated high-spin configurations also exhibit substantial zero-field splitting, with calculated values on the order of GHz.

\begin{figure}[t]
\centering
\includegraphics[width=0.9\linewidth]{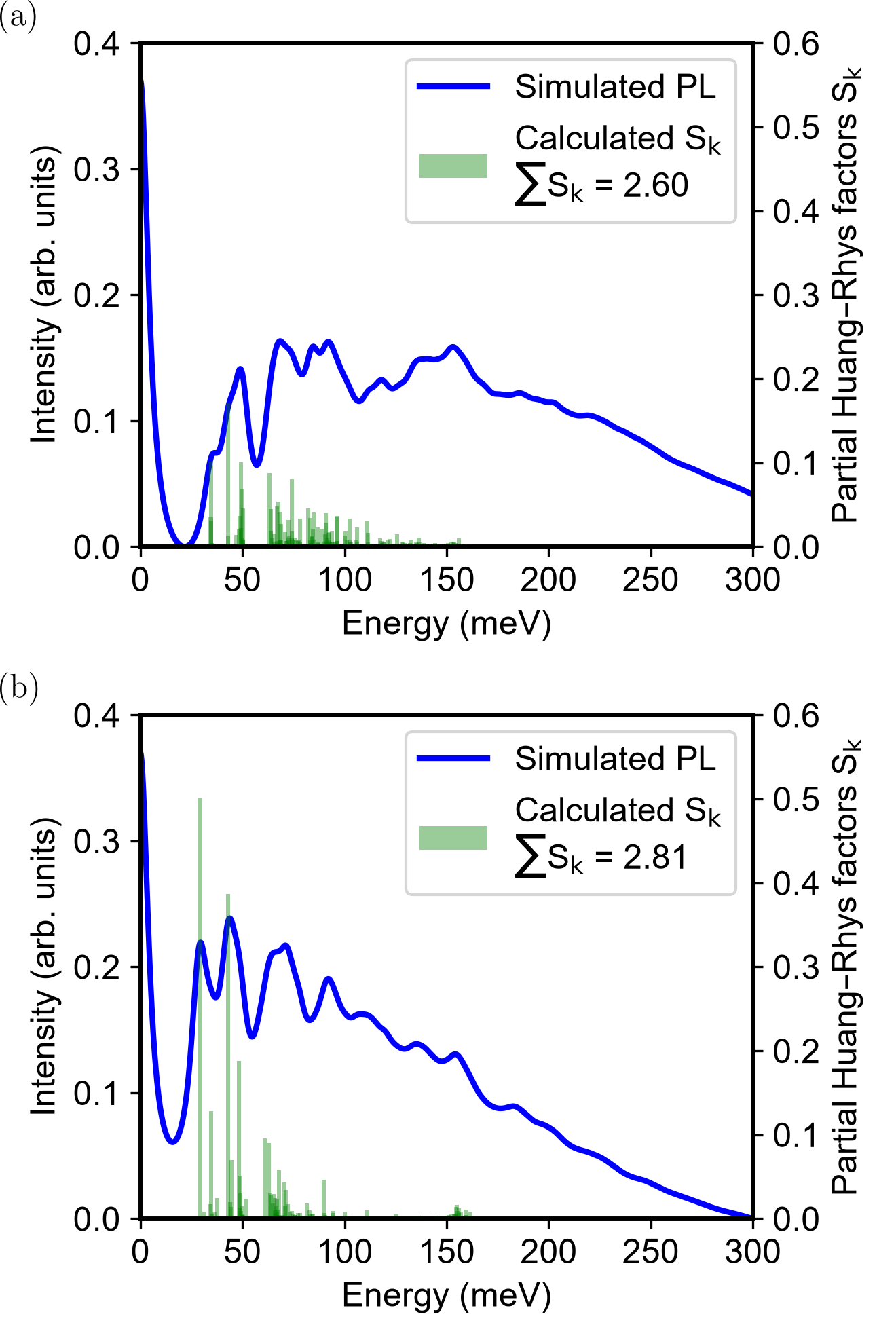}
\caption{Simulated phonon sideband of the (a) $\text{BrV}^-$ defect and (b) $\text{BrV}_{2}^{0}$ defect in diamond shown relative to the ZPL energy in blue. The partial Huang-Rhys factor spectrum is plotted as a function of the phonon energy in green.}
\label{fig:sideband}
\end{figure}

The presence of energetically separated occupied and unoccupied defect levels suggests the possibility of optically active transitions in several of the investigated complexes. The diversity of their electronic structures, arising from the different numbers of vacancies in the complexes, different halogen elements, and charge states, is reflected in a broad range of optical properties. Our calculations predict ZPL energies spanning the near-infrared to the visible regions, accompanied by substantial variations in optical lifetimes and Huang-Rhys factors. Table~\ref{tab:optical} summarizes selected color center candidates exhibiting the most favorable combination of optical properties. Potentially useful optical transitions are identified in both chlorine- and bromine-vacancy complexes. In contrast, the excited states of the substitutional halogen defects are found to be unstable against non-radiative relaxation to the ground state. Among the vacancy complexes, Br-related defects generally exhibit smaller Huang-Rhys factors than their Cl counterparts, indicating weaker electron-phonon coupling and a larger fraction of emission into the ZPL. Both ClV and BrV defects exhibit short optical lifetimes, although their strong coupling to lattice vibrations limits their suitability for applications requiring efficient coherent photon emission. The $\text{BrV}^-$ complex emerges as the most promising emitter, exhibiting optical properties comparable to those of the negatively charged nitrogen vacancy center in diamond. Its simulated phonon sideband is shown in Fig.~\ref{fig:sideband} (a). However, the favorable XV emitters exhibit low-spin ground states, limiting their suitability for spin-based quantum sensing. As an alternative, we identify the $\text{ClV}_{2}^{-2}$ complex as a potential quantum sensor, featuring a spin-quartet ground state with moderate axial zero-field splitting and a small rhombic component. For the corresponding $\text{BrV}_{2}$ complex, the neutral charge state exhibits a Huang-Rhys factor comparable to that of $\text{BrV}^-$, as illustrated in Fig.~\ref{fig:sideband} (b). Although its relatively long optical lifetime may limit its emission intensity, its ZPL lies near the long-wavelength telecommunication bands, where optical-fiber transmission losses are low.

To assess the charge-state dynamics under optical excitation, we focus on the ClV and BrV complexes, which combine the lowest formation energies with favorable optical properties among the investigated defects. Their similar electronic structures give rise to comparable photoionization and recombination characteristics. The negatively charged ClV and BrV defects exhibit optical ionization thresholds of 3.01 eV and 2.64 eV, respectively, exceeding their corresponding ZPL energies by 0.64 eV and 0.16 eV. Furthermore, optical recombination into a double negative charge state is not possible, as no such state exists within the band gap. The neutral ClV and BrV complexes exhibit even higher optical ionization thresholds of 4.11 eV and 3.75 eV, respectively. In contrast, optical recombination from the neutral to negative charge state becomes energetically accessible at substantially lower excitation energies of 2.33 eV and 2.69 eV for ClV and BrV, respectively.

These results suggest that the negatively charged ClV and BrV complexes may exhibit favorable photostability under suitable excitation conditions. Excitation within the phonon sideband can populate the optically excited state without exceeding the ionization threshold, providing an energy window for optical cycling without direct charge-state conversion. Moreover, at photon energies sufficient to ionize the negatively charged defects, optical recombination from the resulting neutral states is also energetically accessible. This competing recombination pathway may facilitate recovery of the negative charge state and reduce persistent charge-state conversion. The extent to which these processes suppress optical blinking, however, depends on their relative transition rates.
For the neutral charge states, the smaller separation between the ZPL energies and the optical recombination thresholds provides a narrower excitation window in which charge-state conversion can be avoided. Consequently, maintaining stable emission from these centers may require more careful selection of the excitation energy to suppress unwanted recombination processes.

\section{Conclusion}

In summary, we have systematically investigated the structural, thermodynamic, electronic, and optical properties of chlorine- and bromine-related defects in diamond using first-principles density functional theory calculations. Our results reveal a strong tendency for both halogen impurities to bind with vacancies, leading to the formation of stable impurity-vacancy complexes. In particular, ClV and BrV exhibit the lowest formation energies among the investigated configurations, with substantial binding energies that compensate for the relatively unfavorable incorporation of isolated substitutional impurities. Both complexes adopt high-symmetry split-vacancy geometries and exhibit deep acceptor behavior, with negatively charged states stable over a broad range of Fermi-level positions. The incorporation of an additional vacancy produces more complex electronic structures and distinct charge-state stability, including an effective double-acceptor transition in $\text{ClV}_{2}$

Our calculations identify several optically active defects with zero-phonon-line energies spanning the visible and near-infrared spectral regions. However, strong electron–phonon coupling generally limits their suitability for applications requiring efficient zero-phonon-line emission. Among the investigated candidates, $\text{BrV}^-$ exhibits the most favorable combination of formation energy and optical properties, with characteristics comparable to those of the established negatively charged nitrogen-vacancy center. The low-spin ground states of the most promising XV emitters limit their potential for spin-based applications, although the spin-quartet $\text{ClV}_{2}^{-2}$ complex represents an alternative candidate for quantum sensing. Furthermore, the neutral $\text{BrV}_{2}$ complex exhibits an optical transition near the long-wavelength telecommunication bands, suggesting potential relevance for fiber-based quantum communication despite its relatively long radiative lifetime.

The calculated photoionization and recombination thresholds further suggest that the negatively charged ClV and BrV centers can support optical excitation without charge-state conversion within suitable excitation-energy windows. The energetic accessibility of competing recombination pathways may additionally facilitate recovery of the negative charge states following photoionization, although the resulting photostability ultimately depends on the corresponding transition rates. Overall, our findings demonstrate that chlorine- and bromine-vacancy complexes constitute a diverse family of optically active defects in diamond. In particular, the favorable thermodynamic and optical characteristics of $\text{BrV}^-$ motivate further experimental investigation, while the broader range of electronic and spin configurations identified here provides a basis for exploring heavier halogen impurities in diamond quantum technologies.

\section*{Data availability statement}
All data supporting the findings in this study are included in the article. Raw calculation data are available from the authors upon reasonable request.

\section*{Conflict of interest statement}
The authors declare no conflicts of interest.

\section*{Acknowledgments}
This work was supported by the Japan Society for the Promotion of Science (JSPS) KAKENHI Grant-in-Aid for Research Activity Start-up Grant Number JP26K24527, and the ICYS research fund at the National Institute for Materials Science. This work was achieved through the use of the Numerical Materials Simulator at the National Institute for Materials Science.

\bibliography{bib.bib}

@article{Tchernij_2026,
title = {NIR-emission of fluorine-related color centers in diamond},
journal = {Diamond and Related Materials},
volume = {163},
pages = {113437},
year = {2026},
issn = {0925-9635},
doi = {https://doi.org/10.1016/j.diamond.2026.113437},
url = {https://www.sciencedirect.com/science/article/pii/S0925963526001482},
author = {S. {Ditalia Tchernij} and M. Ziino and E. Corte and G. Gavello and C. Verona and T. Lühmann and G. Verona-Rinati and G. Petrini and F. Picariello and I.P. Degiovanni and S. Pezzagna and M. Genovese and J. Meijer and P. Olivero and J. Forneris}
}

@article{Filippatos_2025,
    author = {Filippatos, Petros-Panagis and Chroneos, Alexander and Kelaidis, Nikolaos},
    title = {A first-principles investigation of halogen doped diamond and its application to quantum technologies},
    journal = {Journal of Applied Physics},
    volume = {138},
    number = {9},
    pages = {094401},
    year = {2025},
    month = {09},
    issn = {0021-8979},
    doi = {10.1063/5.0279139},
    url = {https://doi.org/10.1063/5.0279139}
}

@article{Yan_2009,
doi = {10.1088/0022-3727/42/14/145407},
url = {https://doi.org/10.1088/0022-3727/42/14/145407},
year = {2009},
month = {jun},
publisher = {},
volume = {42},
number = {14},
pages = {145407},
author = {Yan, Cui Xia and Dai, Ying and Huang, Bai Biao},
title = {DFT study of halogen impurity in diamond},
journal = {Journal of Physics D: Applied Physics}
}

@Article{Tchernij_2020,
author={Ditalia Tchernij, S.
and L{\"u}hmann, T.
and Corte, E.
and Sardi, F.
and Picollo, F.
and Traina, P.
and Brajkovi{\'{c}}, M.
and Crnjac, A.
and Pezzagna, S.
and Pastuovi{\'{c}}, {\v{Z}}
and Degiovanni, I. P.
and Moreva, E.
and Apr{\`a}, P.
and Olivero, P.
and Siketi{\'{c}}, Z.
and Meijer, J.
and Genovese, M.
and Forneris, J.},
title={Fluorine-based color centers in diamond},
journal={Scientific Reports},
year={2020},
month={Dec},
day={09},
volume={10},
number={1},
pages={21537},
issn={2045-2322},
doi={10.1038/s41598-020-78436-6},
url={https://doi.org/10.1038/s41598-020-78436-6}
}

@article{Li_2026,
doi = {10.1088/1361-6463/ae93d3},
url = {https://doi.org/10.1088/1361-6463/ae93d3},
year = {2026},
month = {aug},
publisher = {IOP Publishing},
volume = {59},
number = {33},
pages = {335101},
author = {Li, Weiyin and Wang, Xinghao and Wang, Meng},
title = {First-principles study on the electronic structure and optical properties of fluorine, chlorine, bromine, and iodine-doped diamond},
journal = {Journal of Physics D: Applied Physics}
}

@Article{Yin_2025,
author={Yin, Jianbo
and Zhang, Wenjing},
title={First-Principles Calculation of Electronic Structure and Optical Properties of F-Doped Diamond},
journal={Journal of Electronic Materials},
year={2025},
month={Jul},
day={01},
volume={54},
number={7},
pages={5610-5618},
issn={1543-186X},
doi={10.1007/s11664-025-12033-z},
url={https://doi.org/10.1007/s11664-025-12033-z}
}

@Article{Puthirath_2026,
AUTHOR = {Puthirath, Anand B. and Elkins, Jacob and Kannan, Harikishan and Horne, Alyssa and Chen, Jia-Shiang and Zhang, Hao and Khabashesku, Valery N. and Biswas, Abhijit and Zhang, Xiang and Birdwell, A. Glen and Ivanov, Tony G. and Kentsch, Ulrich and Akhmadaliev, Shavkat and Vajtai, Robert and Ma, Xuedan and Mohite, Aditya D. and Pati, Ranjit and Ajayan, Pulickel M.},
TITLE = {Formation of Fluorine Vacancy (FV) Centers in Diamond},
JOURNAL = {Materials},
VOLUME = {19},
YEAR = {2026},
NUMBER = {3},
ARTICLE-NUMBER = {494},
URL = {https://www.mdpi.com/1996-1944/19/3/494},
PubMedID = {41681184},
ISSN = {1996-1944},
DOI = {10.3390/ma19030494}
}

@article{Goss_2005,
  title = {Vacancy-impurity complexes and limitations for implantation doping of diamond},
  author = {Goss, J. P. and Briddon, P. R. and Rayson, M. J. and Sque, S. J. and Jones, R.},
  journal = {Phys. Rev. B},
  volume = {72},
  issue = {3},
  pages = {035214},
  numpages = {11},
  year = {2005},
  month = {Jul},
  publisher = {American Physical Society},
  doi = {10.1103/PhysRevB.72.035214},
  url = {https://link.aps.org/doi/10.1103/PhysRevB.72.035214}
}

@article{Lindvall_2023,
  title = {Chlorine vacancy in $4H\text{\ensuremath{-}}\mathrm{SiC}$: An NV-like defect with telecom-wavelength emission},
  author = {Bulancea-Lindvall, Oscar and Davidsson, Joel and Armiento, Rickard and Abrikosov, Igor A.},
  journal = {Phys. Rev. B},
  volume = {108},
  issue = {22},
  pages = {224106},
  numpages = {11},
  year = {2023},
  month = {Dec},
  publisher = {American Physical Society},
  doi = {10.1103/PhysRevB.108.224106},
  url = {https://link.aps.org/doi/10.1103/PhysRevB.108.224106}
}

@article{Qiu_2023,
  title = {Origin of structure and zero-phonon-line anomalies of $X\mathrm{V}$ centers in diamond $(X=\mathrm{Si}, \mathrm{Ge}, \mathrm{Sn}, \mathrm{Pb})$},
  author = {Qiu, Chen and Deng, Hui-Xiong and Geng, Songyuan and Wei, Su-Huai},
  journal = {Phys. Rev. B},
  volume = {107},
  issue = {21},
  pages = {214110},
  numpages = {7},
  year = {2023},
  month = {Jun},
  publisher = {American Physical Society},
  doi = {10.1103/PhysRevB.107.214110},
  url = {https://link.aps.org/doi/10.1103/PhysRevB.107.214110}
}

@article{Qiu_2026,
    author = {Qiu, Chen and Liang, Han-Pu and Geng, Songyuan and Chen, Ying and Yan, Xiao-Lan and Deng, Hui-Xiong and Wei, Su-Huai},
    title = {Chemical Control of
Zero-Phonon Line Wavelength in
Diamond Color Centers for Telecom-Band Emission},
    journal = {Journal of the American Chemical Society},
    volume = {148},
    number = {12},
    pages = {13454-13462},
    year = {2026},
    month = {04},
    issn = {0002-7863},
    doi = {10.1021/jacs.6c02983},
    url = {https://doi.org/10.1021/jacs.6c02983}
}

@Article{Bradac_2019,
author={Bradac, Carlo
and Gao, Weibo
and Forneris, Jacopo
and Trusheim, Matthew E.
and Aharonovich, Igor},
title={Quantum nanophotonics with group IV defects in diamond},
journal={Nature Communications},
year={2019},
month={Dec},
day={09},
volume={10},
number={1},
pages={5625},
issn={2041-1723},
doi={10.1038/s41467-019-13332-w},
url={https://doi.org/10.1038/s41467-019-13332-w}
}

@Article{Davidsson_2024,
author={Davidsson, Joel
and Stenlund, William
and Parackal, Abhijith S.
and Armiento, Rickard
and Abrikosov, Igor A.},
title={Na in diamond: high spin defects revealed by the ADAQ high-throughput computational database},
journal={npj Computational Materials},
year={2024},
month={May},
day={23},
volume={10},
number={1},
pages={109},
issn={2057-3960},
doi={10.1038/s41524-024-01292-9},
url={https://doi.org/10.1038/s41524-024-01292-9}
}

@article{Davidsson_2025,
    author = {Davidsson, Joel},
    title = {NV-like defects more common than four-leaf clovers: A perspective on high-throughput point defect data},
    journal = {Applied Physics Letters},
    volume = {127},
    number = {15},
    pages = {150501},
    year = {2025},
    month = {10},
    issn = {0003-6951},
    doi = {10.1063/5.0289896},
    url = {https://doi.org/10.1063/5.0289896}
}

@article{Davies_1976,
    author = {Davies, G. and Hamer, M. F.},
    title = {Optical studies of the 1.945 eV vibronic band in diamond},
    journal = {Proceedings of the Royal Society of London. A. Mathematical and Physical Sciences},
    volume = {348},
    number = {1653},
    pages = {285-298},
    year = {1976},
    month = {02},
    issn = {0080-4630},
    doi = {10.1098/rspa.1976.0039},
    url = {https://doi.org/10.1098/rspa.1976.0039}
}

@article{Doherty_2013,
title = {The nitrogen-vacancy colour centre in diamond},
journal = {Physics Reports},
volume = {528},
number = {1},
pages = {1-45},
year = {2013},
note = {The nitrogen-vacancy colour centre in diamond},
issn = {0370-1573},
doi = {https://doi.org/10.1016/j.physrep.2013.02.001},
url = {https://www.sciencedirect.com/science/article/pii/S0370157313000562},
author = {Marcus W. Doherty and Neil B. Manson and Paul Delaney and Fedor Jelezko and Jörg Wrachtrup and Lloyd C.L. Hollenberg}
}

@article{Gali_2018,
author = {Gali, \'Ad\'am},
title = {Ab initio theory of the nitrogen-vacancy center in diamond},
journal = {Nanophotonics},
volume = {8},
number = {11},
pages = {1907-1943},
year = {2018},
doi = {https://doi.org/10.1515/nanoph-2019-0154},
url = {https://onlinelibrary.wiley.com/doi/abs/10.1515/nanoph-2019-0154}
}

@Article{Wolfowicz_2021,
author={Wolfowicz, Gary
and Heremans, F. Joseph
and Anderson, Christopher P.
and Kanai, Shun
and Seo, Hosung
and Gali, Adam
and Galli, Giulia
and Awschalom, David D.},
title={Quantum guidelines for solid-state spin defects},
journal={Nature Reviews Materials},
year={2021},
month={Oct},
day={01},
volume={6},
number={10},
pages={906-925},
issn={2058-8437},
doi={10.1038/s41578-021-00306-y},
url={https://doi.org/10.1038/s41578-021-00306-y}
}

@Article{Katsumi_2025,
author={Katsumi, Ryota
and Takada, Kosuke
and Jelezko, Fedor
and Yatsui, Takashi},
title={Recent progress in hybrid diamond photonics for quantum information processing and sensing},
journal={Communications Engineering},
year={2025},
month={May},
day={08},
volume={4},
number={1},
pages={85},
issn={2731-3395},
doi={10.1038/s44172-025-00398-2},
url={https://doi.org/10.1038/s44172-025-00398-2}
}

@article{Pezzagna_2021,
    author = {Pezzagna, Sébastien and Meijer, Jan},
    title = {Quantum computer based on color centers in diamond},
    journal = {Applied Physics Reviews},
    volume = {8},
    number = {1},
    pages = {011308},
    year = {2021},
    month = {02},
    issn = {1931-9401},
    doi = {10.1063/5.0007444},
    url = {https://doi.org/10.1063/5.0007444}
}

@article{Weber_2010,
author = {J. R. Weber  and W. F. Koehl  and J. B. Varley  and A. Janotti  and B. B. Buckley  and C. G. Van de Walle  and D. D. Awschalom },
title = {Quantum computing with defects},
journal = {Proceedings of the National Academy of Sciences},
volume = {107},
number = {19},
pages = {8513-8518},
year = {2010},
doi = {10.1073/pnas.1003052107},
URL = {https://www.pnas.org/doi/abs/10.1073/pnas.1003052107}}

@Article{Hensen_2015,
author={Hensen, B.
and Bernien, H.
and Dr{\'e}au, A. E.
and Reiserer, A.
and Kalb, N.
and Blok, M. S.
and Ruitenberg, J.
and Vermeulen, R. F. L.
and Schouten, R. N.
and Abell{\'a}n, C.
and Amaya, W.
and Pruneri, V.
and Mitchell, M. W.
and Markham, M.
and Twitchen, D. J.
and Elkouss, D.
and Wehner, S.
and Taminiau, T. H.
and Hanson, R.},
title={Loophole-free Bell inequality violation using electron spins separated by 1.3 kilometres},
journal={Nature},
year={2015},
month={Oct},
day={01},
volume={526},
number={7575},
pages={682-686},
issn={1476-4687},
doi={10.1038/nature15759},
url={https://doi.org/10.1038/nature15759}
}

@article{Pompili_2021,
author = {M. Pompili  and S. L. N. Hermans  and S. Baier  and H. K. C. Beukers  and P. C. Humphreys  and R. N. Schouten  and R. F. L. Vermeulen  and M. J. Tiggelman  and L. dos Santos Martins  and B. Dirkse  and S. Wehner  and R. Hanson },
title = {Realization of a multinode quantum network of remote solid-state qubits},
journal = {Science},
volume = {372},
number = {6539},
pages = {259-264},
year = {2021},
doi = {10.1126/science.abg1919},
URL = {https://www.science.org/doi/abs/10.1126/science.abg1919}}

@article{Harris_2020,
  title = {Group-III quantum defects in diamond are stable spin-1 color centers},
  author = {Harris, Isaac and Ciccarino, Christopher J. and Flick, Johannes and Englund, Dirk R. and Narang, Prineha},
  journal = {Phys. Rev. B},
  volume = {102},
  issue = {19},
  pages = {195206},
  numpages = {6},
  year = {2020},
  month = {Nov},
  publisher = {American Physical Society},
  doi = {10.1103/PhysRevB.102.195206},
  url = {https://link.aps.org/doi/10.1103/PhysRevB.102.195206}
}

@Article{Pershin_2021,
author={Pershin, Anton
and Barcza, Gergely
and Legeza, {\"O}rs
and Gali, Adam},
title={Highly tunable magneto-optical response from magnesium-vacancy color centers in diamond},
journal={npj Quantum Information},
year={2021},
month={Jun},
day={18},
volume={7},
number={1},
pages={99},
issn={2056-6387},
doi={10.1038/s41534-021-00439-6},
url={https://doi.org/10.1038/s41534-021-00439-6}
}

@article{Corte_2023,
    author = {Corte, Emilio and Andrini, Greta and Nieto Hern\'andez, Elena and Pugliese, Vanna and Costa, Angelo and Magchiels, Goele and Moens, Janni and Tunhuma, Shandirai Malven and Villarreal, Renan and Pereira, Lino M. C. and Vantomme, Andr\'e and Correia, Joao Guilherme and Bernardi, Ettore and Traina, Paolo and Degiovanni, Ivo Pietro and Moreva, Ekaterina and Genovese, Marco and Ditalia Tchernij, Sviatoslav and Olivero, Paolo and Wahl, Ulrich and Forneris, Jacopo},
    title = {Magnesium-Vacancy
Optical Centers in Diamond},
    journal = {ACS Photonics},
    volume = {10},
    number = {1},
    pages = {101-110},
    year = {2023},
    month = {01},
    issn = {2330-4022},
    doi = {10.1021/acsphotonics.2c01130},
    url = {https://doi.org/10.1021/acsphotonics.2c01130}
}

@article{Thiering_2021,
  title = {Magneto-optical spectra of the split nickel-vacancy defect in diamond},
  author = {Thiering, Gerg{\ifmmode \mbox{\H{o}}\else \H{o}\fi{}} and Gali, Adam},
  journal = {Phys. Rev. Res.},
  volume = {3},
  issue = {4},
  pages = {043052},
  numpages = {19},
  year = {2021},
  month = {Oct},
  publisher = {American Physical Society},
  doi = {10.1103/PhysRevResearch.3.043052},
  url = {https://link.aps.org/doi/10.1103/PhysRevResearch.3.043052}
}

@article{Luhmann_2018,
doi = {10.1088/1361-6463/aadfab},
url = {https://doi.org/10.1088/1361-6463/aadfab},
year = {2018},
month = {oct},
publisher = {IOP Publishing},
volume = {51},
number = {48},
pages = {483002},
author = {L\"uhmann, Tobias and Raatz, Nicole and John, Roger and Lesik, Margarita and Rödiger, Jasper and Portail, Marc and Wildanger, Dominik and Kleißler, Felix and Nordlund, Kai and Zaitsev, Alexander and Roch, Jean-François and Tallaire, Alexandre and Meijer, Jan and Pezzagna, Sébastien},
title = {Screening and engineering of colour centres in diamond},
journal = {Journal of Physics D: Applied Physics}
}

@Article{Lee_2013,
author={Lee, Sang-Yun
and Widmann, Matthias
and Rendler, Torsten
and Doherty, Marcus W.
and Babinec, Thomas M.
and Yang, Sen
and Eyer, Moritz
and Siyushev, Petr
and Hausmann, Birgit J. M.
and Loncar, Marko
and Bodrog, Zolt{\'a}n
and Gali, Adam
and Manson, Neil B.
and Fedder, Helmut
and Wrachtrup, J{\"o}rg},
title={Readout and control of a single nuclear spin with a metastable electron spin ancilla},
journal={Nature Nanotechnology},
year={2013},
month={Jul},
day={01},
volume={8},
number={7},
pages={487-492},
issn={1748-3395},
doi={10.1038/nnano.2013.104},
url={https://doi.org/10.1038/nnano.2013.104}
}

@article{Schmidt_1998,
title = {Mechanisms of low temperature growth of diamond using halogenated precursor-gases},
journal = {Diamond and Related Materials},
volume = {7},
number = {2},
pages = {266-271},
year = {1998},
issn = {0925-9635},
doi = {https://doi.org/10.1016/S0925-9635(97)00169-6},
url = {https://www.sciencedirect.com/science/article/pii/S0925963597001696},
author = {I. Schmidt and C. Benndorf}
}

@article{Schmidt_1999,
title = {Using fluorine and chlorine in the diamond CVD process},
journal = {Diamond and Related Materials},
volume = {8},
number = {2},
pages = {231-235},
year = {1999},
issn = {0925-9635},
doi = {https://doi.org/10.1016/S0925-9635(98)00400-2},
url = {https://www.sciencedirect.com/science/article/pii/S0925963598004002},
author = {Ingo Schmidt and Carsten Benndorf}
}

@article{Hadenfeldt_1998,
title = {Adsorption of fluorine and chlorine on the diamond (100) surface},
journal = {Surface Science},
volume = {402-404},
pages = {227-231},
year = {1998},
issn = {0039-6028},
doi = {https://doi.org/10.1016/S0039-6028(98)00003-X},
url = {https://www.sciencedirect.com/science/article/pii/S003960289800003X},
author = {Sven Hadenfeldt and Carsten Benndorf}
}

@Article{Kaminsky_2025,
author={Kaminsky, F. V.
and Ber, B. Ya.
and Kazantsev, D. Yu.
and Shilobreeva, S. N.
and Tokarev, M. V.},
title={Halogens (F, Cl) in Natural Diamond: SIMS Study},
journal={Geochemistry International},
year={2025},
month={Oct},
day={01},
volume={63},
number={10},
pages={861-871},
issn={1556-1968},
doi={10.1134/S0016702925600531},
url={https://doi.org/10.1134/S0016702925600531}
}

@Inbook{Weisskopf_1997,
author="Weisskopf, V.
and Wigner, E. P.",
title="Berechnung der nat{\"u}rlichen Linienbreite auf Grund der Diracschen Lichttheorie",
bookTitle="Part I: Particles and Fields. Part II: Foundations of Quantum Mechanics",
year="1997",
publisher="Springer Berlin Heidelberg",
address="Berlin, Heidelberg",
pages="30--49",
isbn="978-3-662-09203-3",
doi="10.1007/978-3-662-09203-3_3",
url="https://doi.org/10.1007/978-3-662-09203-3_3"
}

@article{Freysoldt_2009,
  title = {Fully Ab Initio Finite-Size Corrections for Charged-Defect Supercell Calculations},
  author = {Freysoldt, Christoph and Neugebauer, J\"org and Van de Walle, Chris G.},
  journal = {Phys. Rev. Lett.},
  volume = {102},
  issue = {1},
  pages = {016402},
  numpages = {4},
  year = {2009},
  month = {Jan},
  publisher = {American Physical Society},
  doi = {10.1103/PhysRevLett.102.016402},
  url = {https://link.aps.org/doi/10.1103/PhysRevLett.102.016402}
}

@article{Freysoldt_2018,
  title = {First-principles calculations for charged defects at surfaces, interfaces, and two-dimensional materials in the presence of electric fields},
  author = {Freysoldt, Christoph and Neugebauer, J\"org},
  journal = {Phys. Rev. B},
  volume = {97},
  issue = {20},
  pages = {205425},
  numpages = {16},
  year = {2018},
  month = {May},
  publisher = {American Physical Society},
  doi = {10.1103/PhysRevB.97.205425},
  url = {https://link.aps.org/doi/10.1103/PhysRevB.97.205425}
}

@article{PBE,
  title = {Generalized Gradient Approximation Made Simple},
  author = {Perdew, John P. and Burke, Kieron and Ernzerhof, Matthias},
  journal = {Phys. Rev. Lett.},
  volume = {77},
  issue = {18},
  pages = {3865--3868},
  numpages = {0},
  year = {1996},
  month = {Oct},
  publisher = {American Physical Society},
  doi = {10.1103/PhysRevLett.77.3865},
  url = {https://link.aps.org/doi/10.1103/PhysRevLett.77.3865}
}

@article{HSE,
author = {Krukau,Aliaksandr V.  and Vydrov,Oleg A.  and Izmaylov,Artur F.  and Scuseria,Gustavo E. },
title = {Influence of the exchange screening parameter on the performance of screened hybrid functionals},
journal = {J. Chem. Phys.},
volume = {125},
number = {22},
pages = {224106},
year = {2006},
doi = {10.1063/1.2404663},
URL = { 
        https://doi.org/10.1063/1.2404663
},
eeprint = { 
        https://doi.org/10.1063/1.2404663
}
}

@misc{Xiong_2025,
      title={$\Delta$SCF in \texttt{VASP} for excited-state defect computations: tips and pitfalls}, 
      author={Yihuang Xiong and Geoffroy Hautier},
      year={2025},
      eprint={2505.04748},
      archivePrefix={arXiv},
      primaryClass={cond-mat.mtrl-sci},
      url={https://arxiv.org/abs/2505.04748}, 
}

@article{PAW1,
  title = {Projector augmented-wave method},
  author = {Bl\"ochl, P. E.},
  journal = {Phys. Rev. B},
  volume = {50},
  issue = {24},
  pages = {17953--17979},
  numpages = {0},
  year = {1994},
  month = {Dec},
  publisher = {American Physical Society},
  doi = {10.1103/PhysRevB.50.17953},
  url = {https://link.aps.org/doi/10.1103/PhysRevB.50.17953}
}

@article{PAW2,
  title = {From ultrasoft pseudopotentials to the projector augmented-wave method},
  author = {Kresse, G. and Joubert, D.},
  journal = {Phys. Rev. B},
  volume = {59},
  issue = {3},
  pages = {1758--1775},
  numpages = {0},
  year = {1999},
  month = {Jan},
  publisher = {American Physical Society},
  doi = {10.1103/PhysRevB.59.1758},
  url = {https://link.aps.org/doi/10.1103/PhysRevB.59.1758}
}

@article{VASP1,
  title = {\textit{Ab initio}   molecular dynamics for liquid metals},
  author = {Kresse, G. and Hafner, J.},
  journal = {Phys. Rev. B},
  volume = {47},
  issue = {1},
  pages = {558--561},
  numpages = {0},
  year = {1993},
  month = {Jan},
  publisher = {American Physical Society},
  doi = {10.1103/PhysRevB.47.558},
  url = {http://link.aps.org/doi/10.1103/PhysRevB.47.558}
}

@article{VASP2,
  title = {Efficient iterative schemes for     \textit{ab initio}   total-energy calculations using a plane-wave basis set},
  author = {Kresse, G. and Furthm\"uller, J.},
  journal = {Phys. Rev. B},
  volume = {54},
  issue = {16},
  pages = {11169--11186},
  numpages = {0},
  year = {1996},
  month = {Oct},
  publisher = {American Physical Society},
  doi = {10.1103/PhysRevB.54.11169},
  url = {http://link.aps.org/doi/10.1103/PhysRevB.54.11169}
}

@article{VASP3,
title = "Efficiency of ab-initio total energy calculations for metals and semiconductors using a plane-wave basis set",
journal = "Comput. Mater. Sci.",
volume = "6",
number = "1",
pages = "15 - 50",
year = "1996",
note = "",
issn = "0927-0256",
doi = "http://dx.doi.org/10.1016/0927-0256(96)00008-0",
url = "http://www.sciencedirect.com/science/article/pii/0927025696000080",
  author = {Kresse, G. and Furthm\"uller, J.}
}

@article{VASP4,
author = {J. Paier and M. Marsman and K. Hummer and G. Kresse and I. C. Gerber and J. G. \'Angy\'an},
title = {Screened hybrid density functionals applied to solids},
journal = {J. Chem. Phys.},
volume = {124},
number = {15},
pages = {154709},
year = {2006},
doi = {10.1063/1.2187006},
}

@misc{Zheng,
  author = {Qujing Zheng},
  title = {Vasp Band Unfolding},
  publisher = {GitHub},
  journal = {GitHub repository},
  howpublished = {\url{https://github.com/QijingZheng/VaspBandUnfolding}}
}

@article{Momma_2011,
author = "Momma, Koichi and Izumi, Fujio",
title = "{{\it VESTA3} for three-dimensional visualization of crystal, volumetric and morphology data}",
journal = "Journal of Applied Crystallography",
year = "2011",
volume = "44",
number = "6",
pages = "1272--1276",
month = "Dec",
doi = {10.1107/S0021889811038970},
url = {https://doi.org/10.1107/S0021889811038970},
}

\end{document}